\documentclass[preprint,12pt,authoryear]{elsarticle}

\usepackage{amssymb,amsmath,natbib,scalefnt,tablefootnote,float}
\usepackage{amsthm,amssymb}
\usepackage{mathtools}
\usepackage{etoolbox}
\AtBeginEnvironment{align}{\setcounter{subeqn}{0}}
\newcounter{subeqn} %

\usepackage{mathrsfs}
\usepackage{footnote}
\usepackage{hyperref}
\usepackage{graphicx}
\graphicspath{{figures/}}
\usepackage{nomencl}
\usepackage{subcaption}
\usepackage{xcolor}

\definecolor{brght}{rgb}{0.825,0.2625,0.15}

\allowdisplaybreaks
\journal{Journal of the Mechanics and Physics of Solids}

\begin{document}

\begin{frontmatter}



\title{Micromorphic Theory for Wave Propagation in One-Dimensional Chiral Beams Incorporating Higher-Order Inertial Terms} 

\author[fl]{Mohsen Farsiani}

\author[fl]{Anil Misra}

\author[tue]{Payam Poorsolhjouy\corref{cor1}}
\ead{p.poorsolhjouy@tue.nl} 
\cortext[cor1]{Corresponding author}

\affiliation[fl]{organization={Florida International University},
            addressline={10555 W Flagler Street},
            city={Miami},
            postcode={33174},
            state={FL},
            country={USA}}

\affiliation[tue]{organization={Eindhoven University of Technology},
            addressline={De Groene Loper 6},
            city={Eindhoven},
            postcode={5612 AP},
            country={The Netherlands}}

\begin{abstract}
Chiral mechanical systems couple deformation modes in unusual ways, offering opportunities to control elastic waves in architected materials. However, the mechanisms linking microscale interactions to macroscopic chirality and dynamics remain insufficiently understood. Here, a higher-order micromorphic continuum framework is developed for wave propagation and dynamic behavior in one-dimensional chiral beams with granular microstructure. The framework utilizes granular micromechanics approach (GMA) to connect grain-scale interactions to macroscopic responses. The envisaged granular motif intrinsically couples axial stretch, shear deformation, and micro-rotations, which can generate non-classical transverse motions under purely extensional loading. Homogenization yields a one-dimensional micromorphic medium of degree one, introducing microstructural degrees of freedom beyond classical continuum kinematics while retaining the essential mechanisms of mechanical chirality. The theory incorporates higher-order effects of grain interactions and consistently describes dispersive wave propagation. Higher-order micro-inertial terms are derived directly from granular kinematics, revealing how micro-inertia governs the emergence of acoustic band gaps and horizontal asymptotes in the high-wavenumber regime. Constitutive relations follow systematically from the underlying micromechanical structure, establishing explicit micro–macro connections for the rational design of chiral granular metamaterials. The governing equations of motion and variationally consistent boundary conditions are obtained within a unified formulation. Wave dispersion analysis show that the interplay between chiral coupling and wavelength selectively controls the propagation of different wave modes. Thus, by bridging granular micromechanics and generalized continuum theory, this physically grounded framework explains how microscale chiral interactions generate macroscopic dynamic responses in slender structures and informs the design and analysis of chiral elastic waveguides and microstructured metamaterials with tailored dynamic and dispersive properties. 
\end{abstract}


\end{frontmatter}
\section{Introduction}
The mechanical behavior of architected and heterogeneous materials is governed by interactions occurring across multiple length scales. Microstructural interactions can introduce intrinsic length scales, additional deformation modes, higher-order stresses, internal resonances, and dispersive wave characteristics that are absent from conventional local elasticity \cite{ref38}. These limitations have motivated the development of generalized continuum theories in which the mechanical energy depends not only on conventional strain measures but also on higher spatial gradients and/or additional microstructural degrees of freedom \cite{ref3}. Such enriched descriptions are particularly important for granular and architected materials, where the effective macroscopic response emerges directly from the finite-scale interactions between their constituent elements.

Related analytical studies of heterogeneous multiphysics media further illustrate the importance of resolving material heterogeneity, coupled fields, and surface/interface contributions at the relevant physical scales. Exact electro-elastostatic solutions based on tensor spherical harmonics have been developed for multiphase functionally graded piezoelectric spheres, explicitly accounting for radial variations in material properties under general electromechanical loading~\cite{ref54}. For dynamic problems at the nanoscale, a generalized spectral magneto-electro-elastodynamic interface theory has been employed to examine how interfacial polarization and elasticity influence the size-dependent resonance and electromagnetic radiation of acoustically actuated piezoelectric nanospheres~\cite{ref36}. An augmented surface impedance formulation has subsequently incorporated surface/interface magnetization, polarization, and elasticity in the fully coupled analysis of acoustically actuated magneto-electro-elastic spherical shells~\cite{ref37}. Although these studies concern spherical multiphysics systems, they reinforce the broader motivation for developing continuum descriptions that explicitly account for the physical mechanisms governing heterogeneous materials at small scales. In the present granular setting, the mechanisms of interest are independent grain-scale motions and finite-scale interactions, motivating a higher-order micromorphic formulation.

Strain-gradient elasticity constitutes one of the foundational frameworks for incorporating finite-scale effects into continuum mechanics. Mindlin's formulation of second-gradient elasticity established a variationally consistent theory involving higher-order stresses and generalized boundary conditions~\cite{ref24}, while subsequent developments demonstrated the ability of gradient theories to describe size-dependent mechanical behavior~\cite{ref25,ref26}. Importantly, higher-order continuum descriptions need not be introduced solely through phenomenological constitutive assumptions; they can also emerge from the underlying mechanics of heterogeneous and microstructured materials. Micromechanical studies have shown that higher-order deformation measures arise naturally from the finite spatial extent of microscopic interactions~\cite{ref4,ref6,ref13,ref27,ref28}. 
A complementary connection between discrete interactions and continuum parameters has been established for crystalline solids by relating anisotropic Toupin--Mindlin first strain-gradient elasticity to lattice dynamics. For cubic crystals of the hexoctahedral class, this approach yields analytical expressions for the classical and strain-gradient elastic moduli, together with the associated characteristic lengths, in terms of atomic force constants evaluated through ab initio calculations~\cite{ref55}. This correspondence demonstrates how higher-order constitutive parameters can be determined from the underlying discrete mechanics while retaining the material symmetry. Such formulations are particularly relevant to wave propagation, for which finite microstructural length scales generate dispersion and additional wave modes at wavelengths comparable to the characteristic structural scale~\cite{ref5,ref8,ref10,ref11,ref23,ref30}. These developments provide a foundation for establishing physically grounded connections between microscale interactions and higher-order continuum behavior.

Granular materials provide a natural setting in which such microstructural effects become particularly pronounced. Their mechanics involve particle translation and rotation, contact deformation, and relative motion between neighboring grains, introducing internal degrees of freedom that cannot, in general, be represented solely by a macroscopic displacement field. Generalized continuum descriptions of granular media have therefore incorporated rotational and higher-order effects explicitly~\cite{ref7,ref12}. In particular, granular-micromechanics-based formulations have demonstrated that grain rotations can serve as independent energetic variables and can support distinct dynamic modes and dispersion characteristics~\cite{ref35}.
Furthermore, such multi-scale frameworks have been successfully employed to explicitly connect the macroscopic stiffness tensors of anisotropic elastic strain-gradient continua to the underlying granular micro-scale, accounting for particle stiffness, morphology, and directional distribution~\cite{pirmoradi2024anisotropic}.
These results highlight the importance of retaining the internal degrees of freedom that directly participate in energy storage and transmission when constructing continuum models of granular systems. More broadly, they suggest that a predictive continuum theory should preserve a direct connection between grain-scale interactions and the macroscopic fields governing the resulting dynamics.

This connection becomes particularly consequential when the granular architecture leads to a chiral response. The absence of reflection symmetry permits couplings between deformation modes that are uncoupled in conventional continua. In a classical Cauchy continuum, the stress tensor is symmetric. Accordingly, it will perform zero mechanical work on independent micro-rotations. Therefore, to capture the coupling between stretch and micro-rotation (chirality), the kinematics must be enriched to allow for asymmetric stress and couple-stresses. In granular architectures, such macroscopic chirality can emerge directly from the geometry and mechanics of grain-scale interactions. For example, \cite{ref14} demonstrated this mechanism in a one-dimensional granular architecture, showing that the coupling between microscopic normal and tangential interactions can generate an effective macroscopic chiral response. Subsequent Cosserat-based formulations and experimental studies established explicit connections between granular micromechanics and stretch--micro-rotation coupling~\cite{ref15,ref16}. One-dimensional chiral bars have also been investigated through effective beam theories and experiments~\cite{ref17,ref18}, while generalized-continuum models have extended the description of chiral microstructures to higher-dimensional systems~\cite{ref19,ref34}. Collectively, these studies demonstrate that chirality in granular architectures can be traced to specific microscopic interactions rather than introduced solely as a phenomenological constitutive feature.

The dynamic implications of this coupling provide further motivation for an enriched continuum description. Chiral mechanical metamaterials can exhibit unconventional wave polarization, acoustic activity, and distinctive propagation characteristics~\cite{ref21,ref22}. Micropolar and micromorphic theories offer natural frameworks for retaining independent microstructural degrees of freedom and have been used to describe dispersive waves, reflection and transmission, and microstructure-induced band gaps in heterogeneous and architected media~\cite{ref20}. 

The effects of chirality on the constitutive behavior and elastodynamics of second-gradient continua, in both passive and active nonreciprocal (odd) elastic systems, have also been studied~\cite{poorsolhjouy2026odd}.
The connection between micromorphic constitutive parameters and discrete dynamics has also been developed within anisotropic Mindlin--Eringen elasticity, where the elastic constants are expressed in terms of atomic force constants and lattice parameters. Applications to diamond and silicon reproduce longitudinal and transverse acoustic and optical branches, with dispersion predictions assessed against experimental data and density functional perturbation theory calculations~\cite{ref56}. Extending this connection, weakly nonlocal micromorphic elasticity relates the continuum equations to lattice dynamics in Fourier space and introduces a systematic hierarchy of approximation orders. For diamond and silicon, sufficiently high-order approximations accurately reproduce the acoustic and optical dispersion branches along the investigated crystallographic directions across the first Brillouin zone~\cite{ref57}. Although these studies address crystalline solids, they provide a methodological precedent for deriving enriched continuum parameters from discrete interactions and assessing the resulting dynamics beyond the long-wavelength limit. However, retaining independent microstructural variables does not, by itself, account for the higher-order spatial interactions associated with a finite-scale granular architecture. Conversely, a strain-gradient description can capture higher-order spatial effects without necessarily retaining the independent internal variables required to represent grain-scale dynamics. Recent higher-degree micromorphic descriptions of one-dimensional granular structures further underscore the importance of combining enriched microstructural kinematics with higher-order spatial interactions~\cite{ref33}. These considerations point to the need for a formulation in which the internal degrees of freedom and finite-scale spatial effects arise consistently from the same underlying granular mechanics.

Despite these advances, a unified continuum description that simultaneously accounts for emergent granular chirality, independent microstructural dynamics, and higher-order dispersive effects in one-dimensional chiral granular bars remains to be established.

In this work, we employ a higher-order granular micromechanics approach (GMA) to systematically bridge the grain-scale kinematics and interaction mechanics of a one-dimensional chiral granular bar with a continuum description. The resulting continuum energy incorporates both macroscopic and independent microstructural degrees of freedom, together with higher-order contributions arising from finite-scale interactions. This formulation establishes explicit micro--macro relations for the constitutive parameters governing conventional deformation, chiral coupling, and higher-order effects. A variational framework is then employed to derive the governing equations and energetically consistent higher-order boundary conditions. The resulting theory captures the coupled axial, transverse, and micro-rotational dynamics and provides a continuum description of dispersive wave propagation beyond the classical long-wavelength regime.

The resulting dispersion characteristics elucidate how granular chirality and higher-order interactions govern modal coupling and finite-wavelength propagation, giving rise to multiple dispersive branches and band gaps beyond those predicted by classical elasticity. By establishing a mechanistic connection between grain-scale interactions and emergent non-classical wave phenomena, the proposed framework provides a physically grounded basis for understanding and designing chiral granular waveguides and architected materials with tailored dispersive and dynamic properties.

\section{Higher-Order Continuum Framework}
This section presents the continuum framework of the higher-order GMA-based micromorphic theory of degree~1 for the analysis of wave propagation in one-dimensional chiral bars with granular microstructure. The formulation is developed within a linear elastic setting and neglects dissipative effects. The underlying theoretical framework for three-dimensional granular media has been established in Refs.~\cite{ref39,ref40,ref41}, to which the reader is referred for comprehensive derivations and theoretical background. Here, the formulation is specialized to the case of one-dimensional chiral granular waveguides.

The proposed model is constructed through a granular micromechanical procedure that systematically links grain-scale interactions to the effective macroscopic response. Owing to the intrinsic chirality of the grain-pair interactions, the resulting continuum exhibits non-classical coupling between axial deformation, transverse motion, and micro-rotational kinematics. These coupling mechanisms generate chiral dynamic effects even under nominally extensional loading conditions and fundamentally influence the dispersive characteristics of the medium.

To accurately capture these phenomena, the bar is modeled as a one-dimensional micromorphic continuum enriched by additional microstructural degrees of freedom associated with the internal motion of the granular constituents. In contrast to classical continuum descriptions, the present higher-order formulation incorporates microstructural interaction effects and nonlocal kinematic measures that become essential for the description of short-wavelength dynamics and band-structure characteristics. The micromechanical foundation of the theory further enables the consistent derivation of constitutive relations, governing equations of motion, and variationally admissible boundary conditions, thereby providing a rigorous framework for the subsequent investigation of dispersive wave propagation and dynamic behavior in chiral granular waveguides.
\subsection{Kinematic Variables}
\begin{figure}[H]
	\begin{center}
		\includegraphics[width=10cm]{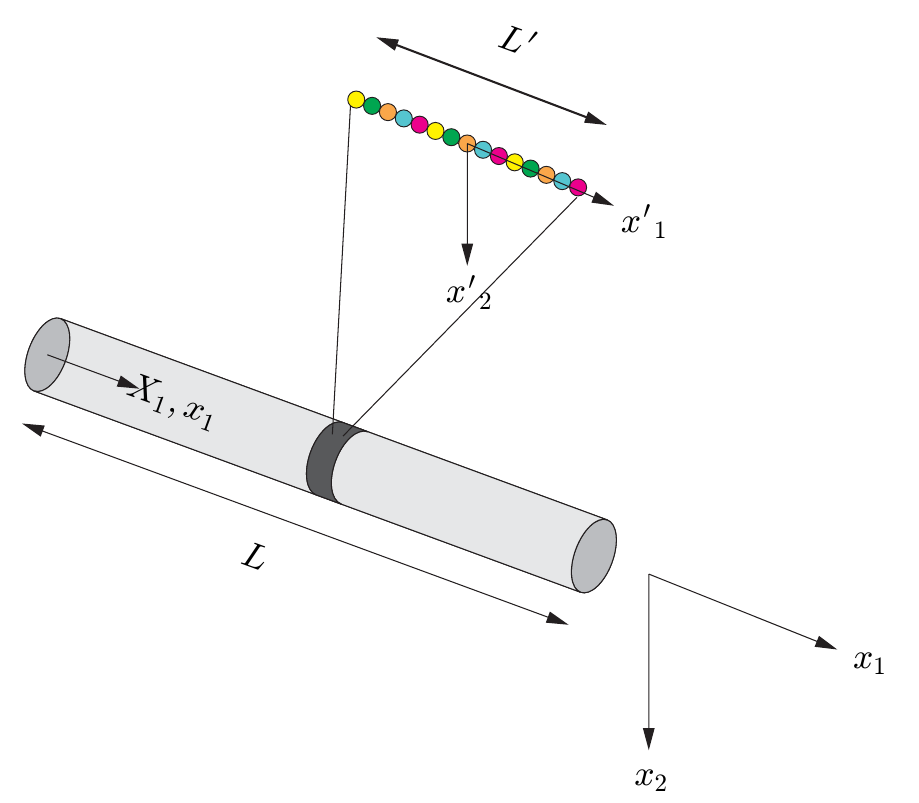}
	\end{center}
\caption{Schematic representation of a two-dimensional continuum defined in the macroscopic coordinate system $(x_1,x_2)$, together with an underlying granular microstructure described in the microscopic coordinate system $(x_1',x_2')$. Each macroscopic material point is composed of an ensemble of grains that may differ in micro-density, morphology, and micromechanical properties, illustrated schematically by grains of different colors.}
	\label{fig1}
\end{figure}
Consider a one-dimensional body of length $L$ possessing an underlying granular microstructure with spatially varying mechanical and inertial properties (hereafter referred to as a \emph{1D granular beam}), as illustrated in Fig.~\ref{fig1}. At the macroscopic scale, the body is modeled as a continuum characterized by a linear mass density $\rho$, such that an infinitesimal material segment $dX_1$ carries mass
\begin{equation}
dm=\rho\, dX_1 .
\end{equation}

A material point $P$ is identified in the reference configuration by the coordinates $({X_1},{X_2}=0)$ and occupies the position $({x_1}={x_1}({X_1},t),\,{x_2}={x_2}({X_1},t))$ in the current configuration, where $x_1$ and $x_2$ denote the macroscopic placement functions in the longitudinal and transverse directions, respectively. The corresponding macroscopic displacement components are therefore
\begin{equation}
u_i=x_i-X_i, 
\qquad
i=1,2.
\end{equation}

At the microscale, the material point \(P\) is associated with a volume element (VE) of characteristic length \(L'=dX_1\), comprising multiple grains. For periodic granular media, the VE coincides with the conventional unit cell, whereas for non-periodic media, it represents a representative volume element (RVE) over which the microscale response can be homogenized. The identification of this homogenized continuum with the discrete granular model relies on the Piola ansatz (see discussion in \cite{ref42}). 

The motion of individual grains within the VE is described by a local coordinate system $({X'_1},{X'_2}=0)$ whose origin coincides with the center of mass of $P$ in the reference configuration. This microscale frame remains parallel to the macroscopic coordinate system and translates with the expansion-point displacement field $\mathbf{u}$. The reference and current positions of a grain centroid are denoted by $({X'_1},{X'_2})$ and $({x'_1}={x'_1}({X_1},{X'_1},t),\, {x'_2}={x'_2}({X_1},{X'_1},t))$, respectively, where ${x'_1}$ and ${x'_2}$ are the microscale placement functions. The corresponding microscale displacement components are defined as
\begin{equation}
u'_1=x'_1-X'_1,
\qquad
u'_2=x'_2-X'_2=x'_2 .
\end{equation}

Deformations at both the macro- and micro-scales are assumed to be infinitesimal, and the displacement fields are taken to be sufficiently smooth with respect to the relevant spatial coordinates. Accordingly,
\begin{align}
u_1 &= u_1(x_1,t), 
\qquad 
u'_1 = u'_1(x_1,x'_1,t), \label{eq1}\\
u_2 &= u_2(x_1,t), 
\qquad 
u'_2 = u'_2(x_1,x'_1,t). \label{eq2}
\end{align}

To establish the connection with classical micromorphic theory,
we consider a second-degree polynomial representation of the
grain displacement within the representative volume element (RVE).
Using the summation convention over repeated indices, this
representation reads \cite{ref39,ref41}
\begin{equation}
	\phi_i=u_i+u'_i
	=\bar{\phi}_i+\psi_{ij}x'_j
	+\psi_{ijk}x'_j x'_k,
	\label{eq3}
\end{equation}
where $\bar{\phi}_i=u_i$ denotes the displacement of the macroscopic
expansion point, which coincides with the RVE center of mass in the
reference configuration, and $x'_j$ denotes the local reference coordinate
measured relative to this point. The second-order tensor $\psi_{ij}$
describes the linear variation of the local displacement and
corresponds to the independent micro-deformation tensor in
Mindlin's classical micromorphic theory \cite{ref38}.
The third-order tensor $\psi_{ijk}$ introduces a quadratic
variation of the local displacement and therefore represents
an additional, second-degree micro-deformation measure.
Accordingly, Eq.~\eqref{eq3} initially provides a second-degree
kinematic description, from which a constrained micromorphic
model is subsequently obtained. The notation follows previous
micromorphic formulations \cite{ref40}.

In Eq.~\eqref{eq3}, the fields $\bar{\phi}_i$, $\psi_{ij}$, and $\psi_{ijk}$ depend only on the macroscopic coordinates $x_i$, while $x'_i$ denotes the microscale coordinate defined in a coordinate system parallel to the macroscopic frame and centered at the reference center of mass of the VE. Equation~\eqref{eq3} is formulated under the assumption of continuity at both the macro- and micro-scales, consistent with Piola’s ansatz for micro–macro kinematic identification (see, e.g., \cite{ref42,ref43}), and assumes infinitesimal deformations of the granular solid.

The kinematic representation in Eq.~\eqref{eq3} contains sufficient microscale information to describe both randomly packed granular materials and engineered metamaterials possessing granular mesostructures. Appropriate assumptions on the structure of the micro-deformation tensors $\psi_{ij}$ and $\psi_{ijk}$ lead to several well-known generalized continuum theories, including micropolar and second-gradient formulations \cite{ref39}.

In the present work, the general kinematic description
in Eq.~\eqref{eq3} is specialized to a one-dimensional
granular-mesostructured solid (hereafter referred to
as a granular beam) undergoing deformation in the
two-dimensional $x_1x_2$ plane. The displacement fields
are assumed to vary only along the macroscopic
coordinate $x_1$, while their local dependence within
the representative volume element is restricted to
the corresponding microscale coordinate $x_1'$.
Accordingly, Eq.~\eqref{eq3} reduces to
\begin{equation}
	\phi_i
	=
	\bar{\phi}_i
	+
	\psi_{i1}x_1'
	+
	\psi_{i11}(x_1')^2,
	\qquad i=1,2.
	\label{eq4}
\end{equation}

For subsequent developments, the micro--macro relative
deformation measures are introduced as \cite{ref15}
\begin{equation}
	\begin{aligned}
		\gamma_{i1} &= \bar{\phi}_{i,1}-\psi_{i1},\\
		\gamma_{i11} &= \psi_{i1,1}-\psi_{i11},
	\end{aligned}
	\qquad i=1,2.
	\label{eq6}
\end{equation}
Here, a comma followed by an index denotes partial
differentiation with respect to the macroscopic spatial
coordinate. Owing to the one-dimensional nature of the
formulation, only derivatives with respect to $x_1$
arise.

If only the displacement component $\phi_1$ is considered and $\gamma_{111}=0$, the resulting formulation corresponds to a first-degree micromorphic rod model \cite{ref39}. This model captures both micro–macro energy transfer (coupling) and intrinsic length-scale effects in the axial deformation of rods. If, in addition, $\gamma_{11}=0$, the formulation reduces to a second-gradient rod model incorporating length-scale effects \cite{ref44}.

To specialize the general micromorphic formulation
to the granular beam considered herein, the quadratic
micro-deformation component $\psi_{111}$ is assumed
to vanish, restricting the longitudinal displacement
field to a linear dependence on the local coordinate
$x_1'$. In addition, the following kinematic
constraints are imposed:
\begin{equation}
	\begin{aligned}
		\gamma_{11}=0
		&\quad\Rightarrow\quad
		\psi_{11}=\bar{\phi}_{1,1},\\
		\gamma_{211}=0
		&\quad\Rightarrow\quad
		\psi_{211}=\psi_{21,1}.
	\end{aligned}
	\label{eq7}
\end{equation}
The first constraint enforces compatibility between
the longitudinal micro-deformation and the macroscopic
displacement gradient, recovering the corresponding
classical kinematic description adopted by
\cite{ref14}.
The second constraint relates the local quadratic
transverse micro-deformation to the macroscopic
gradient of the first-order micro-deformation
component, thereby eliminating $\psi_{211}$
as an independent kinematic variable.
This reduction establishes a connection with
the gradient-based generalized continuum framework
of \cite{ref38}, in which the associated
double stress $\mu_{211}$ is work-conjugate to
$\psi_{21,1}$, subject to the adopted constitutive
formulation. Consequently, the only remaining
independent microscale kinematic variable is
$\psi_{21}$. Under these assumptions, the
displacement fields reduce to
\begin{align}
	\phi_1
	&= \bar{\phi}_1
	+\bar{\phi}_{1,1}x_1',
	\label{eq8}\\
	\phi_2
	&= \bar{\phi}_2
	+\psi_{21}x_1'
	+\psi_{21,1}(x_1')^2.
	\label{eq9}
\end{align}
The reference microdomain and its mass density are taken to be time
independent, and the microscopic origin is chosen such that
$\int_{L'}\rho'x'_1\,dx'_1=0$. For the uncentered polynomial in
Eq.~\eqref{eq9}, the actual transverse center-of-mass displacement is
\begin{equation}
 U_2=\frac{\int_{L'}\rho'\phi_2\,dx'_1}{\int_{L'}\rho'\,dx'_1}
 =\bar{\phi}_2+\frac{\rho_{11}}{\rho}\psi_{21,1},
 \label{eq:COM_actual}
\end{equation}
where the inertia measures are defined in Eq.~\eqref{eq28}.
Thus, $\bar{\phi}_2$ is the constant coefficient of the adopted expansion;
it is not generally equal to $U_2$. The displacement fields in
Eqs.~\eqref{eq8} and \eqref{eq9} are retained without recentering.

The resulting kinematic description also admits
classical beam kinematics as limiting cases.
Suppressing the longitudinal macroscopic displacement
and retaining an independent transverse rotation-like
variable yields a Timoshenko-type kinematic description
at first order in $x_1'$.
Further imposing $\gamma_{21}=0$, such that
$\psi_{21}=\bar{\phi}_{2,1}$, recovers the
corresponding Euler--Bernoulli relation between
transverse displacement and cross-sectional rotation. 

It is important to note that the objective relative displacement between two neighboring grains $n$ and $p$ can be obtained from the kinematic description given in Eq.~\eqref{eq8}--\eqref{eq9}. In particular, the relative displacement components take the form
\begin{align}
\delta^{np}_1 &= \phi^p_1 - \phi^n_1 = \bar{\phi}_{1,1} J^{np}_1 , \\
\delta^{np}_2 &= \phi^p_2 - \phi^n_2 = \psi_{21} J^{np}_1 + \psi_{21,1} J^{np}_2 
= \bar{\phi}_{2,1} J^{np}_1 - \gamma_{21} J^{np}_1 + \psi_{21,1} J^{np}_2 ,
\label{eq10}
\end{align}
where
\[
J^{np}_1 = l^p_1 - l^n_1, 
\qquad
J^{np}_2 = (l^p_1)^2 - (l^n_1)^2
\]
are geometric moment measures, and $l^q_1$ denotes the position vector connecting the reference center of mass of the volume element to the reference centroid of grain $q$ along the $x_1$ direction.

Equation~\eqref{eq10} reveals three distinct microscale (grain-pair) kinematic measures governing the relative motion between neighboring grains, namely
\begin{equation}\label{eq150}
\delta_n = \bar{\phi}_{1,1} J^{np}_1, 
\qquad
\delta_s = \gamma_{21} J^{np}_1, 
\qquad
\delta_\theta = \psi_{21,1} J^{np}_2 .
\end{equation}

Here, $\delta_n$ represents the classical continuum relative displacement in the longitudinal ($x_1$) direction. The quantity $\delta_s$ corresponds to the relative displacement in the transverse ($x_2$) direction arising from the mismatch between the macroscopic displacement gradient $\bar{\phi}_{2,1}$ and the microscale kinematic measure $\psi_{21}$. Finally, $\delta_\theta$ represents an additional contribution to the transverse relative displacement associated with second-gradient effects, which may also be interpreted as the gradient of the rotation field.
\subsubsection{Constitutive Equations}

Let the macroscopic deformation energy density be denoted by $W$, assumed to depend on the continuum kinematic measures introduced previously. Specifically,
\[
W = W(\bar{\phi}_{1,1},\, \gamma_{21},\, \psi_{21,1}) .
\]
It is important to emphasize that $W$ remains invariant under rigid-body rotations, i.e. proper orthogonal transformations $SO(2)$. We note that the relative deformation measure $\gamma_{21} = \bar{\phi}_{2,1} - \psi_{21}$ is objective since the micro-deformation $\psi_{21}$ absorbs the skew-symmetric part of the macroscopic displacement gradient under rigid body rotations. Consequently, the non-objective quantity $\bar{\phi}_{2,1}$ cannot appear explicitly in the energy expression.

The conjugate macroscopic stress measures—hereafter referred to as the \emph{macroscale stress measures}—are defined by
\begin{equation}\label{eq160}
\tau_{11} = \frac{\partial W}{\partial \bar{\phi}_{1,1}}, 
\qquad
\sigma_{21} = \frac{\partial W}{\partial \gamma_{21}}, 
\qquad
\mu_{211} = \frac{\partial W}{\partial \psi_{21,1}},
\end{equation}
where $\tau_{11}$ represents the \emph{Cauchy stress}, $\sigma_{21}$ the \emph{relative stress}, and $\mu_{211}$ the \emph{double stress} (or higher-order stress).

The macroscopic deformation energy density $W$ is obtained as the homogenized result of grain-scale interactions within a representative volume element (VE) of size $L'$, such that
\begin{equation}\label{eq170}
W = \frac{1}{L'} \sum_{\alpha} W_\alpha(\delta_n,\, \delta_s,\, \delta_\theta),
\end{equation}
where $W_\alpha$ denotes the deformation energy, per unit cross-sectional area, associated with the $\alpha$-th interacting grain pair in the VE.

The conjugates to the microscale kinematic measures $(\delta_n,\, \delta_s,\, \delta_\theta)$ are the grain-pair force and moment measures, defined as
\begin{equation}\label{eq180}
f_n = \frac{\partial W_\alpha}{\partial \delta_n}, \qquad
f_s = \frac{\partial W_\alpha}{\partial \delta_s}, \qquad
f_\theta = \frac{\partial W_\alpha}{\partial \delta_\theta},
\end{equation}
all expressed per unit cross-sectional area.

Substituting Eq.~\eqref{eq170} into Eq.~\eqref{eq160} and making use of the kinematic relations (Eqs.~\eqref{eq150} and \eqref{eq180}), one obtains the micro–macro link between stress and force measures as
\begin{equation}
\tau_{11} = \frac{1}{L'} \sum_{\alpha} f_n^\alpha J^{\alpha}_1, \qquad
\sigma_{21} = \frac{1}{L'} \sum_{\alpha} f_s^\alpha J^{\alpha}_1, \qquad
\mu_{211} = \frac{1}{L'} \sum_{\alpha} f_\theta^\alpha J^{\alpha}_2,
\label{eq20}
\end{equation}
where $J^{\alpha}_1$ and $J^{\alpha}_2$ denote the geometric moment measures associated with the $\alpha$-th grain pair (analogous to $J^{np}_1$ and $J^{np}_2$ for grains $n$ and $p$).

To establish the constitutive relations at both the micro- and macro-scales, an explicit expression for the microscale deformation energy $W_\alpha$ is postulated. As a first approximation that is sufficient to elucidate the influence of grain-scale morphology on emergent chiral continuum behavior, the deformation energy of each grain interaction, $\alpha$, is formulated via the following quadratic relationship
\begin{equation}
\begin{aligned}
W_\alpha = &\; \frac{1}{2} K_n^\alpha (\delta_n^\alpha)^2 
+ \frac{1}{2} K_s^\alpha (\delta_s^\alpha)^2 
+ \frac{1}{2} K_\theta^\alpha (\delta_\theta^\alpha)^2  \\
& + K_{ns}^\alpha \, \delta_n^\alpha \delta_s^\alpha
+ K_{n\theta}^\alpha \, \delta_n^\alpha \delta_\theta^\alpha
+ K_{s\theta}^\alpha \, \delta_s^\alpha \delta_\theta^\alpha ,
\end{aligned}
\label{eq21}
\end{equation}
where $K_i^\alpha$ $(i \in \{n, s, \theta, ns, n\theta, s\theta\})$ are the stiffnesses associated with the corresponding deformation mechanisms for the grain pair $\alpha$, all possessing the dimension of force per unit length. Specifically, $K_n^\alpha$ represents the axial (normal) stiffness, $K_s^\alpha$ the shear stiffness, and $K_\theta^\alpha$ the rotational stiffness. The coefficients $K_{ns}^\alpha$, $K_{n\theta}^\alpha$, and $K_{s\theta}^\alpha$ capture coupling effects between normal–shear, normal–rotational, and shear–rotational modes, respectively. Such coupling terms are motivated by both experimental observations and discrete simulations of granular aggregates and metamaterials \cite{ref35,ref45}.

The grain-pair forces and moment measures defined in Eq.~\eqref{eq180} are thus obtained from Eq.~\eqref{eq21} as
\begin{equation}
\begin{bmatrix}
f_n \\
f_s \\
f_\theta
\end{bmatrix}
=
\begin{bmatrix}
K_n^\alpha & K_{ns}^\alpha & K_{n\theta}^\alpha \\
K_{ns}^\alpha & K_s^\alpha & K_{s\theta}^\alpha \\
K_{n\theta}^\alpha & K_{s\theta}^\alpha & K_\theta^\alpha
\end{bmatrix}
\begin{bmatrix}
\delta_n^\alpha \\
\delta_s^\alpha \\
\delta_\theta^\alpha
\end{bmatrix}.
\label{eq22}
\end{equation}
By substituting Eq.~\eqref{eq22} into the micro–macro relation~\eqref{eq20}, the emergent macroscopic constitutive relations are obtained as
\begin{equation}
\begin{bmatrix}
\tau_{11} \\
\sigma_{21} \\
\mu_{211}
\end{bmatrix}
=
\begin{bmatrix}
C_n & C_{ns} & C_{n\theta} \\
C_{ns} & C_s & C_{s\theta} \\
C_{n\theta} & C_{s\theta} & C_\theta
\end{bmatrix}
\begin{bmatrix}
\bar{\phi}_{1,1} \\
\gamma_{21} \\
\psi_{21,1}
\end{bmatrix},
\label{eq23}
\end{equation}
where the effective (macroscale) stiffness coefficients are defined as
\begin{equation}
\begin{aligned}
C_n     &= \frac{1}{L'} \sum_{\alpha} K_n^\alpha (J^{\alpha}_1)^2, 
&\quad C_s     &= \frac{1}{L'} \sum_{\alpha} K_s^\alpha (J^{\alpha}_1)^2, 
&\quad C_\theta &= \frac{1}{L'} \sum_{\alpha} K_\theta^\alpha (J^{\alpha}_2)^2, \\
C_{ns}   &= \frac{1}{L'} \sum_{\alpha} K_{ns}^\alpha (J^{\alpha}_1)^2, 
&\quad C_{n\theta} &= \frac{1}{L'} \sum_{\alpha} K_{n\theta}^\alpha J^{\alpha}_1 J^{\alpha}_2, 
&\quad C_{s\theta} &= \frac{1}{L'} \sum_{\alpha} K_{s\theta}^\alpha J^{\alpha}_1 J^{\alpha}_2 .
\end{aligned}
\label{eq24}
\end{equation}

In general, appropriate scaling of the grain-scale stiffnesses with the volume element size $L'$ leads to finite, non-trivial macroscopic stiffnesses. For the present work, all macroscale stiffnesses are assumed to exist and to be non-vanishing. A rigorous homogenization approach could be employed in future studies to establish the precise scaling relations between micro- and macrostructural parameters.

The corresponding macroscopic deformation energy density, consistent with Eqs.~\eqref{eq180}, \eqref{eq20}, and\eqref{eq23}, is expressed as
\begin{equation}
\begin{split}
&W = \frac{1}{2} C_n (\bar{\phi}_{1,1})^2
+ \frac{1}{2} C_s (\gamma_{21})^2
+ \frac{1}{2} C_\theta (\psi_{21,1})^2
+ C_{ns} \bar{\phi}_{1,1}\gamma_{21}
+ C_{n\theta} \bar{\phi}_{1,1}\psi_{21,1}\\
&\qquad+ C_{s\theta} \gamma_{21}\psi_{21,1}.
\end{split}
\label{eq25}
\end{equation}

Finally, the positive definiteness of the strain energy requires the following conditions \cite{horn2012matrix}:
\begin{equation}
\begin{split}
&C_n > 0, \qquad 
C_n C_s > (C_{ns})^2,\\
&C_n C_s C_\theta + 2 C_{ns} C_{n\theta} C_{s\theta} 
> C_n (C_{s\theta})^2 + C_s (C_{n\theta})^2 + C_\theta (C_{ns})^2.
\label{eq26}
\end{split}
\end{equation}
\subsection{Governing Equations of Motion}

The equations of motion for the one-dimensional granular rod are derived by means of Hamilton’s principle. In variational form, Hamilton’s principle requires the action functional to be stationary, namely,
\begin{equation}
\int_{t_0}^{t_1} \left( \delta \hat{T} - \delta \hat{W} + \delta \hat{W}_{\mathrm{ext}} \right)\, dt = 0,
\label{eq15}
\end{equation}
where $\delta$ denotes the first variation, and $\hat{T}$, $\hat{W}$, and $\hat{W}_{\mathrm{ext}}$ represent the total kinetic energy, the total deformation energy, and the work of external forces, respectively.

The total kinetic energy of the granular beame is given by
\[
\hat{T} = \int_{L} T\, dx,
\]
where $T$ is the kinetic energy density. Direct substitution of the
assumed kinematic fields in Eqs.~\eqref{eq8} and \eqref{eq9} into the
microscopic kinetic-energy integral gives
\begin{align}
T
&=\frac{1}{L'}\int_{L'}\frac12\rho'\dot\phi_i\dot\phi_i\,dx'_1
\notag\\
&=\frac12\rho\dot{\bar\phi}_1^{\,2}
 +\frac12\rho\dot{\bar\phi}_2^{\,2}
 +\frac12\rho_{11}\dot{\bar\phi}_{1,1}^{\,2}
 +\frac12\rho_{11}\dot\psi_{21}^{\,2}
\notag\\
&\quad+\rho_{11}\dot{\bar\phi}_2\dot\psi_{21,1}
 +\rho_{111}\dot\psi_{21}\dot\psi_{21,1}
 +\frac12\rho_{1111}\dot\psi_{21,1}^{\,2}.
\label{eq16}
\end{align}
Here, $\rho'$ is the reference microscale mass density in the adopted
one-dimensional normalization, and an overdot denotes differentiation
with respect to time. The term
$\rho_{11}\dot{\bar\phi}_2\dot\psi_{21,1}$ couples the velocity of the
expansion point to the gradient of the micro-deformation velocity.
It is retained because the quadratic microscopic displacement generally
has a nonzero mass-weighted mean. K\"onig's theorem~\cite{ref46} separates
translation and relative motion when the translational velocity is the
actual center-of-mass velocity; it does not eliminate this term when
$\bar\phi_2$ is retained as the constant coefficient of Eq.~\eqref{eq9}.

The inertia measures appearing in Eq.~\eqref{eq16} are defined as follows \cite{ref39}:
\begin{align}
&\rho =
\frac{1}{L'}\int_{L'}\rho'\, dx'_1,
\quad
\rho_{11} =
\frac{1}{L'}\int_{L'}\rho' (x'_1)^2\, dx'_1,
\quad
\rho_{111} =
\frac{1}{L'}\int_{L'}\rho' (x'_1)^3\, dx'_1,
\quad\notag\\
&\rho_{1111} =
\frac{1}{L'}\int_{L'}\rho' (x'_1)^4\, dx'_1.\label{eq28}
\end{align}

The quantity $\rho$ represents the macroscopic mass density, obtained as the average of the microscale mass density $\rho'$ over the representative volume element (VE). On the other hand, the higher-order inertia measures introduced in Eq.~\eqref{eq28} depend on the spatial distribution of $\rho'$, and therefore inherently encode the characteristic length scales relevant to the dynamic response of the medium. In particular, the inertia measure $\rho_{111}$ arises from an asymmetric microscale mass distribution within the VE—for instance, in microscopically graded granular materials—and vanishes for symmetric microscale mass-density distributions \cite{ref41}.

A noteworthy consequence of Eq.~\eqref{eq28} is that the corresponding dynamic length scales are not independent material parameters; rather, they are all determined by the underlying distribution of $\rho'$. Thus, once the microscale mass-density distribution within the VE is specified, these inertia measures—and hence the associated dynamic length scales—are fully determined.

For independent local velocity measures
$(\dot{\bar\phi}_2,\dot\psi_{21},\dot\psi_{21,1})$, the transverse
kinetic energy has the mass matrix
\begin{equation}
 \mathsf G=\begin{bmatrix}
 \rho&0&\rho_{11}\\
 0&\rho_{11}&\rho_{111}\\
 \rho_{11}&\rho_{111}&\rho_{1111}
 \end{bmatrix}.
\end{equation}
Its strict positive definiteness requires
\begin{equation}
 \rho>0,\qquad \rho_{11}>0,\qquad
 \rho\rho_{11}\rho_{1111}-\rho\rho_{111}^{\,2}
 -\rho_{11}^{\,3}>0.
 \label{eq:inertia_positive}
\end{equation}
These conditions hold for a positive mass density on a nondegenerate
interval. In particular,
$\rho\rho_{1111}>\rho_{11}^{\,2}$, so the parameter $\chi$ introduced
below satisfies $\chi>1$. Singular discrete mass distributions require
separate treatment.

It is further emphasized that the kinetic energy in Eq.~\eqref{eq16} follows directly from the adopted kinematic ansatz in Eqs.~\eqref{eq8} and \eqref{eq9}. The additional velocity-gradient terms are therefore not introduced a priori, as is often the case in higher-order continuum theories where such terms are postulated primarily to improve dispersive predictions. Instead, they emerge naturally from the non-uniform velocity distribution within the VE. In this sense, Eq.~\eqref{eq16} extends the classical continuum-mechanics expression for kinetic energy by incorporating contributions associated with microscale velocity heterogeneity, and generalizes analogous forms proposed in nonlocal strain-gradient elasticity (see, e.g., \cite{ref47}). Similar velocity-gradient contributions have also been reported in gradient elasticity models for lattices with distributed mass \cite{ref48}, in homogenized descriptions of heterogeneous materials with micro-inertia \cite{ref49}, and in nonlinear pantographic beam models aimed at capturing wave dispersion effects associated with distributed masses along rigid links \cite{ref50}.

In Eq.~\eqref{eq15}, the quantity
\[
\delta \hat{W}=\int_{L}\delta W\,dx
\]
denotes the variation of the total macroscale deformation energy. Using the stress measures introduced previously, this variation can be written as
\begin{align}
&\delta \hat{W}
=
-\int_{L}{\tau_{11}}_{,1}\,\delta \bar{\phi}_1\,dx
-\int_{L}{\sigma_{21}}_{,1}\,\delta \bar{\phi}_2\,dx
-\int_{L}\left(\mu_{211,1}+\sigma_{21}\right)\delta \psi_{21}\,dx\notag\\
&\qquad+
\Big[\tau_{11}\,\delta \bar{\phi}_1\Big]_{x=0}^{x=L}
+
\Big[\sigma_{21}\,\delta \bar{\phi}_{2}\Big]_{x=0}^{x=L}
+
\Big[\mu_{211}\,\delta \psi_{21}\Big]_{x=0}^{x=L}.
\label{eq18}
\end{align}

The term $\delta \hat{W}_{\mathrm{ext}}$ in Eq.~\eqref{eq15} represents the variation of the total external potential energy and is expressed as
\begin{align}
&\delta \hat{W}_{\mathrm{ext}}
=
\int_{L} \Im_1\,\delta \bar{\phi}_1\,dx
+
\int_{L} \Im_2\,\delta \bar{\phi}_2\,dx
+
\int_{L} \wp\,\delta \psi_{21}\,dx\notag\\
&\qquad+
\Big[t_1\,\delta \bar{\phi}_1\Big]_{x=0}^{x=L}
+
\Big[t_2\,\delta \bar{\phi}_2\Big]_{x=0}^{x=L}
+
\Big[T_{21}\,\delta \psi_{21}\Big]_{x=0}^{x=L}.
\label{eq19}
\end{align}

Here, $\Im_1$ and $\Im_2$ denote the non-contact body force per unit length, $t_1$ and $t_2$  represent the contact traction applied at the boundaries, $\wp$ is the non-contact body double force per unit length (interpretable as body couple per unit length), and $T_{21}$ denotes the corresponding contact double traction (or couple). Substituting Eqs.~\eqref{eq16}, \eqref{eq18}, and \eqref{eq19} into Hamilton’s principle, Eq.~\eqref{eq15}, yields
\begin{align}
0={}&\int_{t_0}^{t_1}\int_0^L
 \left[\tau_{11,1}+\Im_1-\rho\ddot{\bar\phi}_1
 +(\rho_{11}\ddot{\bar\phi}_{1,1})_{,1}\right]
 \delta\bar\phi_1\,dx\,dt
\notag\\
&+\int_{t_0}^{t_1}\int_0^L
 \left[\sigma_{21,1}+\Im_2-\rho\ddot{\bar\phi}_2
 -\rho_{11}\ddot\psi_{21,1}\right]
 \delta\bar\phi_2\,dx\,dt
\notag\\
&+\int_{t_0}^{t_1}\int_0^L
 \Big[\mu_{211,1}+\sigma_{21}+\wp
 -(\rho_{11}-\rho_{111,1})\ddot\psi_{21}
\notag\\[-2pt]
&\hspace{39mm}
 +(\rho_{1111}\ddot\psi_{21,1})_{,1}
 +(\rho_{11}\ddot{\bar\phi}_2)_{,1}\Big]
 \delta\psi_{21}\,dx\,dt
\notag\\
&+\int_{t_0}^{t_1}
 \left[(t_1-\tau_{11}-\rho_{11}\ddot{\bar\phi}_{1,1})
 \delta\bar\phi_1\right]_0^L\,dt
\notag\\
&+\int_{t_0}^{t_1}
 \left[(t_2-\sigma_{21})\delta\bar\phi_2\right]_0^L\,dt
\notag\\
&+\int_{t_0}^{t_1}
 \Big[(T_{21}-\mu_{211}-\rho_{11}\ddot{\bar\phi}_2
 -\rho_{111}\ddot\psi_{21}
\notag\\[-2pt]
&\hspace{42mm}
 -\rho_{1111}\ddot\psi_{21,1})\delta\psi_{21}\Big]_0^L\,dt.
\label{eq200}
\end{align}

Equation~\eqref{eq200} establishes the weak form of the governing balance laws and the associated natural boundary conditions. In the absence of non-contact body forces and body double forces, $\Im_1=\Im_2=\wp=0$, substitution of the constitutive relations~\eqref{eq23}, with all effective inertia measures assumed spatially uniform, yields the following field equations for $0<x<L$:
\begin{subequations}\label{eq230}
	\begin{align}
		&C_n\bar\phi_{1,11}+C_{ns}\bar\phi_{2,11}
		-C_{ns}\psi_{21,1}+C_{n\theta}\psi_{21,11}
		\notag\\
		&\qquad=\rho\ddot{\bar\phi}_1
		-\rho_{11}\ddot{\bar\phi}_{1,11},
		\label{eq230-1}\\
		&C_{ns}\bar\phi_{1,11}+C_s\bar\phi_{2,11}
		-C_s\psi_{21,1}+C_{s\theta}\psi_{21,11}
		\notag\\
		&\qquad=\rho\ddot{\bar\phi}_2+\rho_{11}\ddot\psi_{21,1},
		\\
		&C_{ns}\bar\phi_{1,1}+C_{n\theta}\bar\phi_{1,11}
		+C_s\bar\phi_{2,1}+C_{s\theta}\bar\phi_{2,11}
		+C_\theta\psi_{21,11}-C_s\psi_{21}
		\notag\\
		&\qquad=\rho_{11}\ddot\psi_{21}
		-\rho_{1111}\ddot\psi_{21,11}
		-\rho_{11}\ddot{\bar\phi}_{2,1}.
	\end{align}
\end{subequations}
These equations describe the coupled evolution of the macroscopic displacement fields, $\bar{\phi}_1$ and $\bar{\phi}_2$, and the microstructural deformation descriptor, $\psi_{21}$. The enriched kinematics give rise to both gradient-inertia terms and inertial coupling between $\bar{\phi}_2$ and $\psi_{21}$.

The corresponding natural boundary conditions at $x=0$ and $x=L$ are
\begin{equation}\label{eq33}
	\begin{aligned}
		&\big(t_1-C_n\bar\phi_{1,1}-C_{ns}\bar\phi_{2,1}
		+C_{ns}\psi_{21}-C_{n\theta}\psi_{21,1}
		-\rho_{11}\ddot{\bar\phi}_{1,1}\big)\delta\bar\phi_1=0,
		\\
		&\big(t_2-C_{ns}\bar\phi_{1,1}-C_s\bar\phi_{2,1}
		+C_s\psi_{21}-C_{s\theta}\psi_{21,1}\big)\delta\bar\phi_2=0,
		\\
		&\big(T_{21}-C_{n\theta}\bar\phi_{1,1}
		-C_{s\theta}\bar\phi_{2,1}+C_{s\theta}\psi_{21}
		-C_\theta\psi_{21,1}
		\\
		&\qquad-\rho_{11}\ddot{\bar\phi}_2
		-\rho_{111}\ddot\psi_{21}
		-\rho_{1111}\ddot\psi_{21,1}\big)\delta\psi_{21}=0.
	\end{aligned}
\end{equation}
The applied boundary quantities follow the bracket convention adopted in Eq.~\eqref{eq19}; the corresponding outward-normal tractions are obtained by multiplying the internal boundary quantities by the endpoint normal, $n=-1$ at $x=0$ and $n=+1$ at $x=L$. Each relation in Eq.~\eqref{eq33} applies wherever the associated field variation is unrestricted; a prescribed essential boundary condition instead sets that variation to zero.

Equation~\eqref{eq33} shows that the generalized boundary forces contain acceleration-dependent contributions inherited from the kinetic energy. These contributions follow directly from the variational formulation and must be retained for consistency between the bulk equations and the boundary conditions.

A particular distinction arises for the kinetic-energy term proportional to $\rho_{111}$. Under the assumption of spatially uniform inertia measures,
\[
\rho_{111}\dot\psi_{21}\dot\psi_{21,1}
=\frac{1}{2}\rho_{111}
\big(\dot\psi_{21}^{\,2}\big)_{,1},
\]
and hence
\[
\int_0^L
\rho_{111}\dot\psi_{21}\dot\psi_{21,1}\,\mathrm{d}x
=
\frac{1}{2}\rho_{111}
\big[\dot\psi_{21}^{\,2}\big]_0^L.
\]
This term therefore contributes exclusively to the spatial boundary terms in the variational statement. Consequently, $\rho_{111}$ enters the natural boundary condition associated with $\psi_{21}$ in Eq.~\eqref{eq33}, but does not appear in the bulk balance laws~\eqref{eq230}. This cancellation relies on spatial uniformity; a spatially varying $\rho_{111}$ would also produce a bulk contribution.

The acceleration-dependent natural boundary conditions are thus a direct consequence of the adopted microstructural inertia. Related dynamic boundary contributions have also been reported in nonlocal strain-gradient rod formulations~\cite{ref47}.

\section{Wave Propagation in One-Dimensional Granular Chiral Continua}
In this study, wave propagation is investigated in an unbounded, macroscopically homogeneous one-dimensional continuum exhibiting coupled macro- and micro-scale dynamics along the \(x_1\)-direction. Considering the governing equations of motion in Eq.~\eqref{eq230}, harmonic plane-wave solutions are sought in the form
\begin{equation}\label{eq39}
{{\bar \phi }_1} = \operatorname{Re}\!\left[A e^{i(kx-\omega t)}\right],\qquad
{{\bar \phi }_2} = \operatorname{Re}\!\left[B e^{i(kx-\omega t)}\right],\qquad
{\psi _{21}} = \operatorname{Re}\!\left[C e^{i(kx-\omega t)}\right],
\end{equation}
where \(A\), \(B\), and \(C\) are, in general, complex-valued amplitudes, \(k\) is the angular wavenumber, \(\omega\) is the angular frequency, and \(i=\sqrt{-1}\). For brevity, the qualifiers ``angular'' will be omitted hereafter, and \(k\) and \(\omega\) will simply be referred to as the wavenumber and frequency, respectively.

Substitution of the wave solutions, Eq.~\eqref{eq39}, into the equations of motion, Eq.~\eqref{eq230}, yields the homogeneous algebraic system

\begin{equation}\label{eq400}
\resizebox{\textwidth}{!}{$
\begin{bmatrix}
C_n k^2 - (\rho+\rho_{11}k^2)\omega^2 & C_{ns}k^2 & ikC_{ns} + k^2C_{n\theta} \\
C_{ns}k^2 & C_s k^2 - \rho\omega^2 & ikC_s + k^2C_{s\theta} - ik\rho_{11}\omega^2 \\
-ikC_{ns} + k^2C_{n\theta} & -ikC_s + k^2C_{s\theta} + ik\rho_{11}\omega^2 & C_\theta k^2 + C_s - (\rho_{11}+\rho_{1111}k^2)\omega^2
\end{bmatrix}
\begin{bmatrix}
A\\
B\\
C
\end{bmatrix}
=
\begin{bmatrix}
0\\
0\\
0
\end{bmatrix}.
$}
\end{equation}
%
%
We note that while all wave components are coupled, only the coupling between the amplitudes of $\bar{\phi}_2$ and ${\psi}_{21}$ depend on the frequency. This frequency-dependent coupling arises from the retained translational–microstructural kinetic coupling.


To facilitate the subsequent analysis, the characteristic velocities \(c_0\), \(c_1\), \(c_2\), \(c_3\), \(c_4\), and \(c_5\), together with the characteristic length scales \(\varepsilon_1\) and \(\varepsilon_2\), are introduced as
\begin{equation}\label{eq410}
\begin{split}
&c_0^2 = \frac{{{C_n}}}{\rho },\quad c_1^2 = \frac{{{C_s}}}{\rho },\quad c_2^2 = \frac{{{C_{ns}}}}{\rho },\quad c_3^2 = \frac{{{C_\theta }}}{{{\rho _{11}}}},\quad c_4^2 = \frac{{{C_{n\theta}}}}{{\sqrt {\rho {\rho _{11}}} }},\\
&c_5^2 = \frac{{{C_{s\theta}}}}{{\sqrt {\rho {\rho _{11}}} }},\quad\varepsilon _1^2 = \frac{{{\rho _{11}}}}{\rho },\quad\varepsilon _2^4 = \frac{{{\rho _{1111}}}}{\rho }
\end{split}
\end{equation}
In addition, the following nondimensional parameters are introduced:
\begin{equation}\label{eq420}
\begin{split}
&p = \frac{{\varepsilon_1}}{{c_0}},\quad
\gamma_1 = \frac{{c_1}}{{c_0}},\quad
\gamma_2 = \frac{{c_2}}{{c_0}},\quad
\gamma_3 = \frac{{c_3}}{{c_0}},\quad
\gamma_4 = \frac{{c_4}}{{c_0}},\quad
\gamma_5 = \frac{{c_5}}{{c_0}},\quad\\
&\chi = \frac{{\varepsilon_2}}{{\varepsilon_1}},\quad
\eta = p\omega,\quad
\xi = \varepsilon_1 k 
\end{split}
\end{equation}
By employing the definitions introduced in Eqs.~\eqref{eq410} and \eqref{eq420}, the eigenvalue problem in Eq.~\eqref{eq400} can be recast in nondimensional form. The resulting system admits nontrivial solutions provided that
\begin{equation}\label{eq430}
\begin{split}
&-(\xi^2+1)\big[1+(\chi^4-1)\xi^2\big]\eta^6
\\
&+\Big\{\gamma_1^2\chi^4\xi^6
 +\big[(\gamma_1^2+1)(\chi^4-1)+\gamma_3^2\big]\xi^4
 +(\gamma_3^2+1)\xi^2+\gamma_1^2\Big\}\eta^4
\\
&+\Big\{-\Lambda_1\xi^6
 +\big[-\gamma_1^2\gamma_3^2+\gamma_1^2-\gamma_2^4
 -\gamma_3^2+\gamma_4^4+\gamma_5^4\big]\xi^4
 +(\gamma_2^4-\gamma_1^2)\xi^2\Big\}\eta^2
\\
&+\Lambda_2\xi^6=0,
\end{split}
\end{equation}
where the auxiliary parameters group the highest-order wavenumber
coefficients as
\begin{equation}\label{eq_Lambda}
\begin{aligned}
\Lambda_1&=\gamma_1^2(\gamma_3^2+\chi^4)
 -\gamma_2^4\chi^4-\gamma_5^4,\\
\Lambda_2&=\gamma_1^2(\gamma_3^2-\gamma_4^4)
 -\gamma_2^4\gamma_3^2
 +2\gamma_2^2\gamma_4^2\gamma_5^2-\gamma_5^4.
\end{aligned}
\end{equation}
Equivalently, with scaling the amplitudes as
$(A/\varepsilon_1,B/\varepsilon_1,C)$, the dispersion relation given in Eq.~\eqref{eq430} can be rewritten as a dimensionless eigenproblem in the form of $(\mathsf K - \eta^2\mathsf M)\mathbf q=0$, with
\begin{equation}
\mathsf M=\begin{bmatrix}
1+\xi^2&0&0\\
0&1&i\xi\\
0&-i\xi&1+\chi^4\xi^2
\end{bmatrix},
\end{equation}
and
\begin{equation}
\mathsf K=\begin{bmatrix}
\xi^2&\gamma_2^2\xi^2&i\gamma_2^2\xi+\gamma_4^2\xi^2\\
\gamma_2^2\xi^2&\gamma_1^2\xi^2&i\gamma_1^2\xi+\gamma_5^2\xi^2\\
-i\gamma_2^2\xi+\gamma_4^2\xi^2&-i\gamma_1^2\xi+\gamma_5^2\xi^2&
\gamma_1^2+\gamma_3^2\xi^2
\end{bmatrix}.
\label{eq:dimensionless_matrices}
\end{equation}
We note that the mass matrix is positive definite for $\chi>1$.

The highest power of the dimensionless frequency $\eta$ in
Eq.~\eqref{eq430} is six. Under the strict energetic admissibility
conditions and for $\xi>0$, the generalized Hermitian eigenproblem
therefore yields three positive-frequency branches together with their
negative-frequency counterparts, representing the
conjugate harmonic description.

\section{Results and Discussion}

The dispersion relation derived above is now used to examine the influence of constitutive coupling and microstructural inertia on wave propagation. The analysis first establishes the physical consequence and admissible ranges of the dimensionless parameters, then characterizes the dispersion spectrum and wave velocities for a representative parameter set. Parametric studies subsequently assess the effects of coupling and higher-order inertia on the modal response.

\subsection{Dimensionless parameters and admissibility}

Before analyzing the solutions of Eq.~\eqref{eq430}, it is useful to examine the physical significance of the dimensionless parameters appearing therein. The parameters \(\gamma_i\) (\(i=1,2,3\)) represent ratios of characteristic wave velocities and therefore quantify the relative importance of the underlying propagation mechanisms. In contrast, the dimensionless parameter \(\chi\) may be expressed as
$\chi=\left(\rho\rho_{1111}/\rho_{11}^2\right)^{1/4},$
highlighting the role of higher-order inertia in the dynamic response of the medium. For a uniform micro-scale mass density \(\rho'\), substitution of Eq.~\eqref{eq28} yields \(\chi=1.1583\). More generally, different distributions of \(\rho'\) give rise to different values of \(\chi\), thereby altering the inertial characteristics and, consequently, the wave propagation behavior of the medium.

The parameter variations must also satisfy the strain-energy
conditions in Eq.~\eqref{eq26}. In the present dimensionless notation,
these require
\begin{equation}
 \gamma_1^2>\gamma_2^4,\qquad \Lambda_2>0,
 \label{eq:dimensionless_stability}
\end{equation}
in addition to the positive reference stiffness and mass density.
The definitions involving squared characteristic quantities are used
here for the nonnegative coupling coefficients of the selected parameter
set. A signed stiffness coupling must be carried as a signed ratio in
the eigenproblem rather than represented by the square of a real velocity.

\subsection{Dispersion spectrum and stop band}

\begin{figure}[H]
	\begin{center}
		\includegraphics[width=14cm]{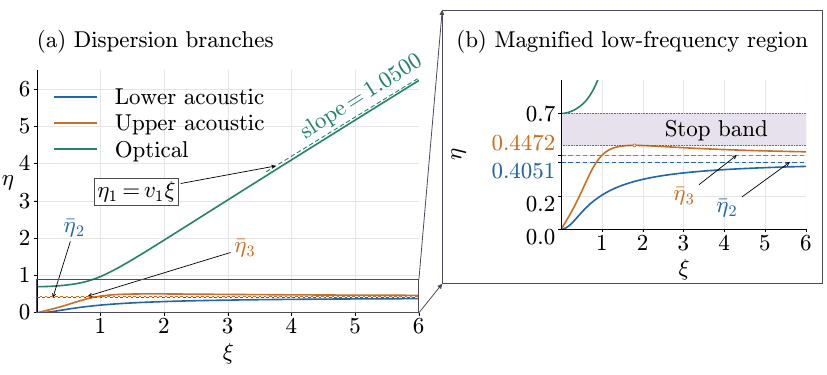}
	\end{center}
\caption{Dispersion relations for wave propagation in a one-dimensional chiral granular medium, expressed in terms of the dimensionless wavenumber $\xi=\varepsilon_1 k$ and dimensionless angular frequency $\eta$. (a) Dispersion branches and their asymptotes $\eta=v_1\xi$, $\eta=\bar\eta_2$, and $\eta=\bar\eta_3$, given by Eqs.~\eqref{eq_asymp1}--\eqref{eq_asymp3}. (b) Framed magnification of the low-frequency region, showing the acoustic asymptotes and the stop band.}
	\label{fig20}
\end{figure}

To establish a reference response, we consider a granular medium characterized by the dimensionless parameters $\gamma_1 = 0.7$, $\gamma_2 = 0.8$, $\gamma_3 = 0.6$, $\gamma_4 = 10^{-6}$, $\gamma_5 = 10^{-6}$, and $\chi = 1.1583$.
The adopted parameter set satisfies the energetic admissibility
conditions and is employed to investigate the wave-propagation
characteristics predicted by the model. The solutions of
Eq.~\eqref{eq430} for the dimensionless frequency are shown in
Fig.~\ref{fig20}. For plotting and branch comparison, the three
positive frequencies are ordered increasingly at each positive
wavenumber.

The dispersion spectrum comprises two acoustic branches, both
originating at the origin, and one optical branch emerging at a
nonzero dimensionless frequency. The cutoff frequency of the optical
branch is obtained by setting $\xi=0$ in Eq.~\eqref{eq430}, which yields
$\eta=\gamma_1$.

In the short-wavelength limit, $\xi\to+\infty$, the dispersion
relation admits one unbounded branch and two branches with finite
limiting frequencies. For the unbounded branch, the scaling
$\eta=O(\xi)$ yields the leading-order balance
$-(\chi^4-1)\xi^4\eta^6
 +\gamma_1^2\chi^4\xi^6\eta^4=0$.
For the bounded branches, retaining the leading $O(\xi^6)$ terms gives
\begin{equation}
 \gamma_1^2\chi^4\eta^4-\Lambda_1\eta^2+\Lambda_2=0.
\end{equation}
Accordingly, the unbounded branch and the two bounded branches have
the asymptotic forms
\begin{align}
 \eta_1&\sim v_1\xi,\qquad v_1=\gamma_1\sqrt{\frac{\chi^4}{\chi^4-1}},
 \label{eq_asymp1}\\
 \eta_2&\longrightarrow\bar\eta_2\equiv
 \sqrt{\frac{\Lambda_1-
 \sqrt{\Lambda_1^2-4\gamma_1^2\chi^4\Lambda_2}}
 {2\gamma_1^2\chi^4}},
 \label{eq_asymp2}\\
 \eta_3&\longrightarrow\bar\eta_3\equiv
 \sqrt{\frac{\Lambda_1+
 \sqrt{\Lambda_1^2-4\gamma_1^2\chi^4\Lambda_2}}
 {2\gamma_1^2\chi^4}},
 \label{eq_asymp3}
\end{align}
where $\gamma_1>0$, $\chi>1$, and the nonnegative square roots are
selected. Here, the asymptotic subscripts identify the unbounded,
lower bounded, and upper bounded branches, respectively; the plotted
curves are labeled by increasing frequency.
The dimensionless coefficient $v_1$ is the asymptotic slope of the
optical (green) branch, while $\bar\eta_2$ and $\bar\eta_3$ are the
limiting frequencies of the lower (blue) and upper (orange) acoustic
branches, respectively. The dashed lines in Fig.~\ref{fig20} identify
the oblique asymptote $\eta=v_1\xi$ from Eq.~\eqref{eq_asymp1} and
the horizontal asymptotes $\eta=\bar\eta_2$ and
$\eta=\bar\eta_3$ from Eqs.~\eqref{eq_asymp2} and
\eqref{eq_asymp3}. The framed magnified panel resolves the two
finite limiting frequencies and the stop band.

These expressions reveal the distinct asymptotic characteristics of
the three dispersion branches, as illustrated in Fig.~\ref{fig20}.
The optical branch exhibits an oblique asymptote, whereas both
acoustic branches approach finite limiting frequencies. For the
adopted parameter set, the limiting acoustic frequencies are
approximately $0.4051$ and $0.4472$, and the optical asymptotic slope
is approximately $1.0500$. The finite acoustic limits alone do not
determine the stop-band edge, because an acoustic branch may attain
its maximum at a finite wavenumber.

For the present parameter set, numerical maximization of the upper
acoustic frequency gives $\eta\simeq0.5066$ at $\xi\simeq1.7955$.
The optical branch has its minimum at the cutoff $\eta=0.7$.
The resulting stop band is approximately $0.5066<\eta<0.7$.
The absence of real wavenumbers within this interval can also be
checked by treating Eq.~\eqref{eq430} as a polynomial in $\xi^2$ at
fixed frequency and testing for nonnegative real roots.
This interval is intrinsically associated with the spectral structure
of the governing wave equation.

\subsection{Phase and group velocities}

\begin{figure}[H]
	\begin{center}
		\includegraphics[width=10cm]{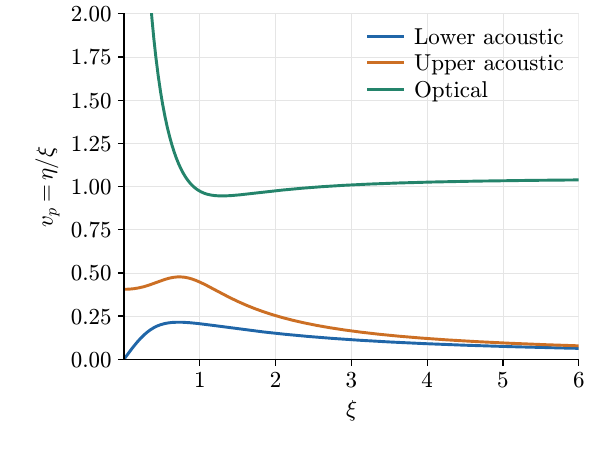}
	\end{center}
\caption{Phase-velocity dispersion curves for the two acoustic branches and the optical branch as functions of the dimensionless wavenumber $\xi=\varepsilon_1 k$ in a one-dimensional chiral granular medium.}
	\label{fig30}
\end{figure}

For each wave branch, the corresponding dimensionless phase velocity, \(v_p\), and group velocity, \(v_g\), are defined as
\begin{equation}\label{eq440}
v_p = \frac{\eta}{\xi},
\qquad
v_g = \frac{d\eta}{d\xi}.
\end{equation}
Fig.~\ref{fig30} presents the phase-velocity dispersion
characteristics of the two acoustic branches and the optical branch.
The phase velocity is evaluated as $v_p=\eta/\xi$ for each branch.
A separation between curves in this representation should not be
identified directly with a frequency band gap, which is determined
from the frequency--wavenumber spectrum.

As the nondimensional wavenumber increases, the phase velocities of
both acoustic branches tend to zero because their frequencies remain
bounded. In contrast, the optical phase velocity approaches
$\gamma_1\sqrt{\chi^4/(\chi^4-1)}\simeq1.0500$.
This separation reflects the distinct short-wavelength behavior of
the bounded acoustic branches and the unbounded optical branch.

\begin{figure}[H]
	\begin{center}
		\includegraphics[width=10cm]{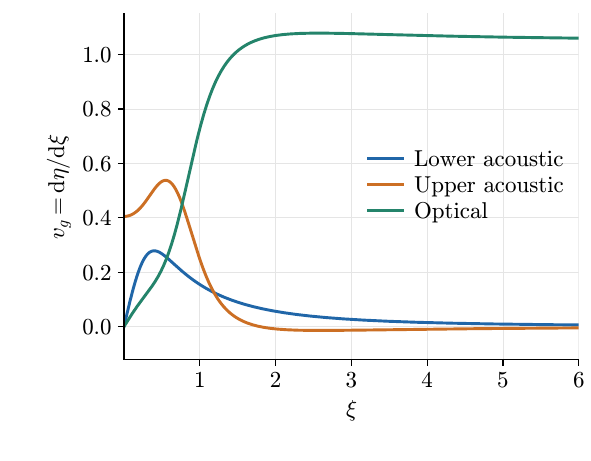}
	\end{center}
\caption{Group-velocity dispersion curves for the two acoustic branches and the optical branch as functions of the dimensionless wavenumber $\xi=\varepsilon_1 k$ in a one-dimensional chiral granular medium.}
	\label{fig40}
\end{figure}

The corresponding group-velocity dispersion curves for the two
acoustic branches and the optical branch are shown in
Fig.~\ref{fig40}. The group velocity is the slope of each dispersion
branch and describes wave-packet transport for isolated modes of
the present conservative system. An interval absent from a
velocity plot does not, by itself, determine a frequency stop band.

Both acoustic branches exhibit maxima in their group velocities at
intermediate nondimensional wavenumbers. For the adopted parameter
set, the lower acoustic branch reaches a maximum of approximately
$0.2788$ at $\xi\simeq0.3991$, while the upper acoustic branch reaches
a maximum of approximately $0.5379$ at $\xi\simeq0.5503$.
Beyond its frequency maximum at $\xi\simeq1.7955$, the upper acoustic
branch has a negative group velocity before approaching its horizontal
asymptote. Thus, for positive wavenumber, its phase and group velocities
have opposite signs in this regime.

As the nondimensional wavenumber tends to infinity, both acoustic
group velocities tend to zero. Their phase velocities also tend to
zero, consistently with the finite limiting frequencies. This behavior
indicates weak wave-packet transport in the short-wavelength limit;
spatial localization does not follow from the dispersion slopes alone.

The optical group velocity increases from zero, reaches approximately
$1.0790$ at $\xi\simeq2.5677$, and subsequently approaches the same
limit as the optical phase velocity, approximately $1.0500$.
The optical mode therefore retains a finite wave-packet velocity in
the short-wavelength regime.

\subsection{Influence of coupling and higher-order inertia}

In the following, the influence of the dimensionless coupling
parameter $\gamma_2$ and the higher-order inertial parameter $\chi$
on the dispersion characteristics and the corresponding group and
phase velocities is examined. Unless otherwise stated, the nondimensional wavenumber is fixed at $\xi=\pi/2$.
The coupling sweep is restricted to $-0.83\leq\gamma_2\leq0.83$,
with the remaining parameters fixed at their reference values;
this interval satisfies Eq.~\eqref{eq:dimensionless_stability}.
Because $\gamma_2$ enters through $\gamma_2^2$, the negative half
of this sweep repeats the same nonnegative stiffness ratio and
does not represent a reversal of the signed chiral stiffness.

\begin{figure}[H]
	\begin{center}
		\includegraphics[width=10cm]{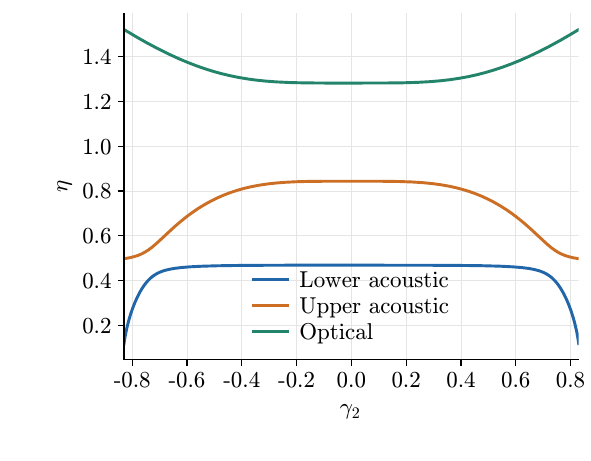}
	\end{center}
\caption{Variation of the dimensionless angular frequency $\eta$ with the dimensionless parameter $\gamma_2$ at a fixed dimensionless wavenumber $\xi=\varepsilon_1 k=\pi/2$ in a one-dimensional chiral granular medium.}
	\label{fig41}
\end{figure}

The influence of $\gamma_2$ on the dispersion characteristics is
illustrated in Fig.~\ref{fig41}. The three frequency curves are even
functions of $\gamma_2$, consistently with the secular equation.
The optical frequency increases with increasing $|\gamma_2|$,
whereas both acoustic frequencies decrease over the selected
admissible interval. The changes become more pronounced toward
the ends of the interval.

The origin of this mode dependence can be seen in
Eq.~\eqref{eq:dimensionless_matrices}. The coupling terms linking
axial displacement to transverse displacement and micro-rotation
scale as $\gamma_2^2\xi^2$ and $i\gamma_2^2\xi$, respectively.
Their relative contributions therefore depend on both the
wavelength and the relative amplitudes and phases of the three
motions in each mode.

\begin{figure}[H]
	\begin{center}
		\includegraphics[width=10cm]{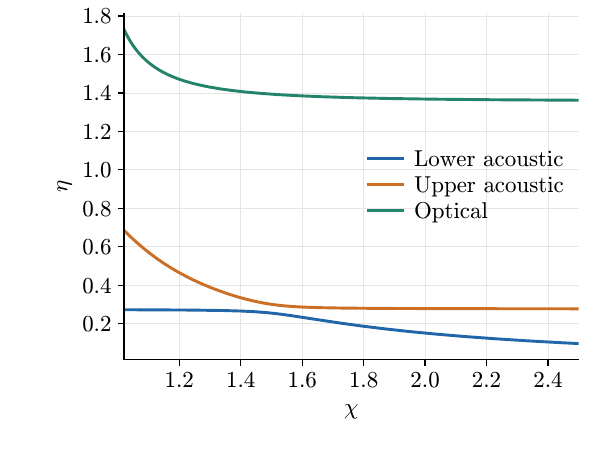}
	\end{center}
\caption{Variation of the dimensionless angular frequency $\eta$ with the dimensionless parameter $\chi$ at a fixed dimensionless wavenumber $\xi=\varepsilon_1 k=\pi/2$ in a one-dimensional chiral granular medium.}
	\label{fig42}
\end{figure}

The influence of $\chi$ is illustrated in Fig.~\ref{fig42} for
$1.02\leq\chi\leq2.5$. Values below unity are excluded because they
are incompatible with the mass-moment admissibility condition.
At fixed values of the other dimensionless parameters, all three
ordered frequencies are nonincreasing with $\chi$: only the
$(3,3)$ entry of $\mathsf M$ increases, while $\mathsf K$ remains
unchanged. The response is branch dependent, with a pronounced
redistribution of sensitivity between the acoustic branches.
Such a parameter sweep describes a family of effective inertial
properties; changing a particular microscopic mass distribution
may also change other inertia measures and constitutive parameters.

\begin{figure}[H]
	\begin{center}
		\includegraphics[width=10cm]{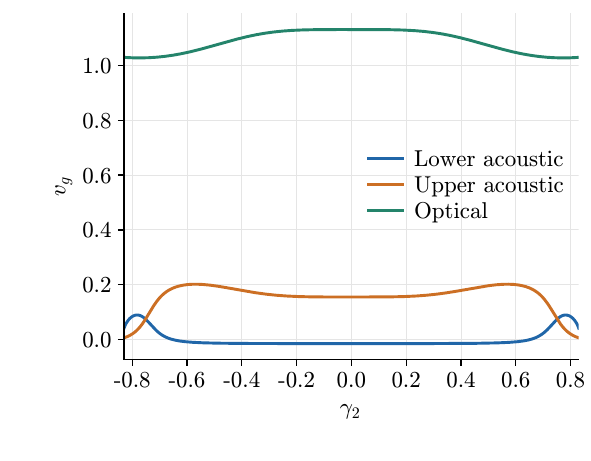}
	\end{center}
\caption{Variation of the group velocity with the dimensionless parameter $\gamma_2$ at a fixed dimensionless wavenumber $\xi=\varepsilon_1 k=\pi/2$ in a one-dimensional chiral granular medium.}
	\label{fig43}
\end{figure}

\begin{figure}[H]
	\begin{center}
		\includegraphics[width=10cm]{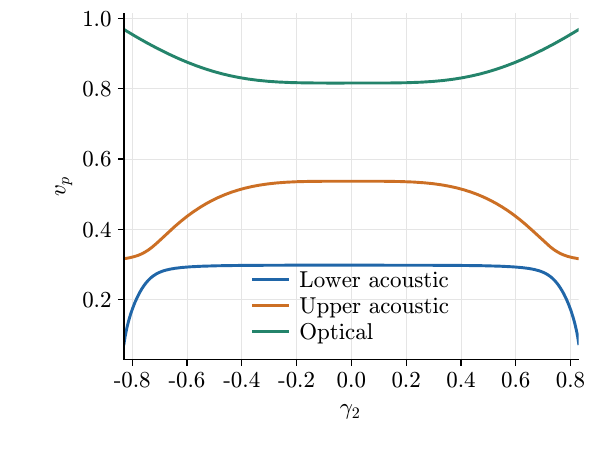}
	\end{center}
    \caption{Variation of the phase velocity with the dimensionless parameter $\gamma_2$ at a fixed dimensionless wavenumber $\xi=\varepsilon_1 k=\pi/2$ in a one-dimensional chiral granular medium.}
	\label{fig44}
\end{figure}

Figures~\ref{fig43} and~\ref{fig44} show how coupling affects
the group and phase velocities, respectively, at $\xi=\pi/2$.
The phase velocity $\eta/\xi$ measures the slope of the line
from the origin to a point on a dispersion branch, whereas
the group velocity $\mathrm{d}\eta/\mathrm{d}\xi$ measures
the local tangent slope. Increasing $|\gamma_2|$ from $0$
to $0.6$ raises the optical branch at this wavenumber but
flattens its local slope. Over the same interval, the upper
acoustic branch shifts downward and becomes steeper. Thus,
the phase and group velocities change in opposite directions
on each of these two branches.

At $\xi=\pi/2$, the acoustic group velocities cross at
$|\gamma_2|\simeq 0.751$ (Fig.~\ref{fig43}). The phase velocities
retain their frequency ordering throughout the sweep
(Fig.~\ref{fig44}). At $|\gamma_2|=0.8$, for example, the lower
and upper acoustic branches have dimensionless phase velocities
of $0.173$ and $0.321$, respectively, but their group velocities
are $0.084$ and $0.020$. The reversal therefore concerns the
slopes of the two branches, which remain separated in frequency.

The effect of coupling on these slopes also depends on
wavelength. Evaluating the same eigenproblem at $\xi=\pi/4$
(twice the wavelength) and increasing $|\gamma_2|$ from $0.6$
to $0.8$ reduces the lower acoustic group velocity from $0.672$
to $0.199$ and increases the upper acoustic group velocity
from $0.153$ to $0.437$. At $\xi=\pi/2$, the same increase
in coupling has the opposite effect on each branch. The lower
acoustic group velocity rises from $-0.009$ to $0.084$,
changing sign, while the upper acoustic group velocity falls
from $0.200$ to $0.020$.

\begin{figure}[H]
	\begin{center}
		\includegraphics[width=10cm]{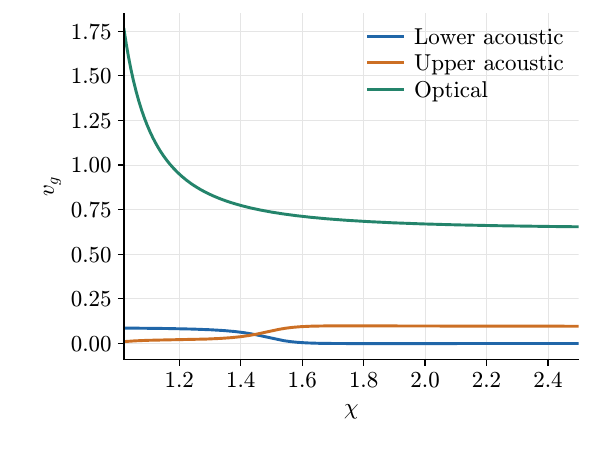}
	\end{center}
	\caption{Variation of the group velocity with the dimensionless parameter $\chi$ at a fixed dimensionless wavenumber $\xi=\varepsilon_1 k=\pi/2$ in a one-dimensional chiral granular medium.}
	\label{fig45}
\end{figure}

\begin{figure}[H]
	\begin{center}
		\includegraphics[width=10cm]{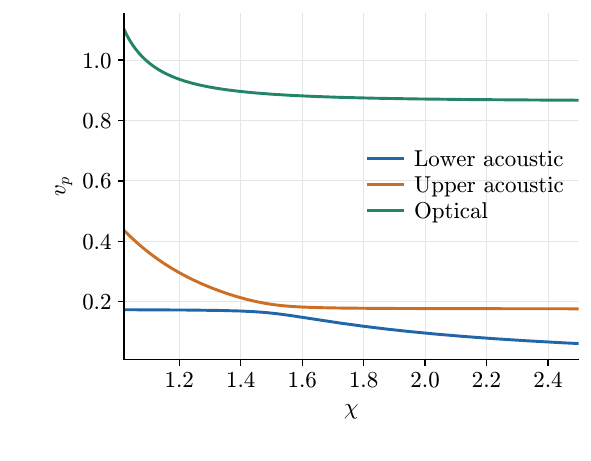}
	\end{center}
\caption{Variation of the phase velocity with the dimensionless parameter $\chi$ at a fixed dimensionless wavenumber $\xi=\varepsilon_1 k=\pi/2$ in a one-dimensional chiral granular medium.}
	\label{fig46}
\end{figure}

The effects of varying $\chi$ on the group and phase velocities
at $\xi=\pi/2$ are shown in Figs.~\ref{fig45} and~\ref{fig46},
respectively. The optical group velocity decreases over the
selected interval, while the acoustic group velocities exhibit
branch-dependent variations. In particular, the lower acoustic
group velocity can become negative as $\chi$ increases, reflecting
a local negative slope of the associated dispersion branch.

The phase-velocity curves in Fig.~\ref{fig46} follow precisely
the frequency curves in Fig.~\ref{fig42}, scaled by $2/\pi$.
Thus, their ordering is preserved and all three phase velocities
are nonincreasing with $\chi$ over the selected interval.
These results demonstrate that the inertial coupling retained in
Eq.~\eqref{eq16} affects both modal frequencies and wave-packet
velocities and must be included consistently in the parametric analysis.

\section{Conclusions}

A higher-order granular micromechanics-based micromorphic framework has been developed to describe the dynamic behavior and wave propagation within one-dimensional chiral granular bars. The formulation establishes a direct connection between grain-scale interactions and the resulting continuum response, while retaining the independent microstructural degrees of freedom and higher-order effects required to describe finite-wavelength dynamics. In contrast to classical continuum descriptions, the proposed framework consistently incorporates the intrinsic coupling between axial deformation, transverse motion, and micro-rotation arising from the chiral granular architecture. The constitutive relations, governing equations of motion, and variationally consistent boundary conditions are derived within a unified formulation, providing a physically grounded continuum description of the underlying granular dynamics.

The resulting wave-propagation analysis demonstrates that the
higher-order micromorphic structure gives rise to a multi-branch
dispersive spectrum consisting of two acoustic branches and one
optical branch in the positive-frequency domain. The acoustic
branches originate at zero frequency, whereas the optical branch
has the finite cutoff $\eta=\gamma_1$. In the short-wavelength
regime, the acoustic branches approach finite limiting frequencies,
while the optical branch is asymptotically linear with slope
$\gamma_1\sqrt{\chi^4/(\chi^4-1)}$. For the representative parameter
set, the upper acoustic branch reaches a finite-wavenumber maximum
of approximately $0.5066$, giving a stop band approximately over
$0.5066<\eta<0.7$.

The phase- and group-velocity characteristics further reveal the
strongly dispersive nature of the chiral granular medium.
Both acoustic phase velocities tend to zero at large wavenumbers,
and their group velocities also tend to zero. The optical phase
and group velocities approach the common limit of approximately
$1.0500$ for the adopted parameter set. The upper acoustic branch
also supports a negative group velocity beyond its finite-wavenumber
frequency maximum. These features follow from the corrected
translational--microstructural inertial coupling.

The parametric analysis further demonstrates the significant role
of chiral coupling in governing the dispersive characteristics
of the granular medium. At $\xi=\pi/2$, increasing the coupling
magnitude $|\gamma_2|$ lowers the frequencies of both acoustic
branches while raising that of the optical branch. A particularly
interesting consequence of chirality is the reversal of the
relative ordering of the acoustic group velocities, despite the
preservation of the corresponding phase-velocity ordering.
Consequently, a narrowband wave packet associated with the lower acoustic branch can propagate faster than one associated with the upper
acoustic branch, even though its phase velocity is smaller.
Moreover, the influence of chiral coupling is strongly
wavelength-dependent. An increase in coupling strength can
enhance the group velocity of a given acoustic mode at one
wavelength while reducing it at another, with the opposite
behavior observed for the other acoustic mode. These findings
suggest that the interplay between chiral coupling and wavelength
provides a mechanism for selectively controlling the propagation
of different wave modes through the underlying granular
architecture. All parameter variations are restricted by positive
strain energy and admissible mass moments, in particular $\chi>1$
for the nondegenerate microscopic mass distributions considered
here.

Overall, the proposed higher-order GMA-based micromorphic framework provides a mechanistic connection between grain-scale interactions, microstructural dynamics, and emergent dispersive wave behavior in chiral granular beams. By deriving the continuum parameters from the underlying granular architecture rather than prescribing the chiral coupling solely at the macroscopic level, the formulation provides a physically interpretable basis for relating microstructural characteristics to macroscopic wave phenomena. The framework therefore offers a useful theoretical platform for the analysis and future design of chiral granular waveguides and architected materials in which dispersion, modal coupling, and finite-wavelength transmission characteristics can be tailored through the underlying microstructure.
\newpage

\end{document}